%% file: main.tex
\documentclass{article}
\usepackage{arxiv}

\usepackage[T1]{fontenc}
\usepackage{microtype}
\usepackage{graphicx}
\usepackage{booktabs}
\usepackage[font=small,labelfont=bf]{caption}
\usepackage{xcolor}
\usepackage{nicefrac}
\usepackage{enumitem}
\usepackage[authoryear,square,sort]{natbib}
\setcitestyle{aysep={}}
\usepackage[hidelinks,pdfusetitle]{hyperref}
\usepackage{cleveref}

\newcommand{\Description}[2][]{\ignorespaces}

\title{Looking for Trouble: Review Suggestions\\
  Help People Catch AI-Generated Video,\\
  but Make Them Suspect Real Ones}
\renewcommand{\shorttitle}{Looking for Trouble}

\author{
  Konstantin Sturtzkopf \\
  University of Cambridge\\
  Cambridge, UK \\
  \and
  Jake Lyons \\
  University of Cambridge\\
  Cambridge, UK \\
  \and
  Miri Zilka \thanks{Corresponding author}\\
  University of Cambridge\\
  Cambridge, UK \\
  \texttt{mz477@cam.ac.uk}}

\date{}

\begin{document}
\maketitle

\begin{abstract}
Detectors of AI-generated videos are improving, but people's trust in media authenticity continues to degrade. 
We develop an assistant that directs viewers' attention to up to three anomalous regions of a video \textit{without offering a verdict}, and ask whether this improves their ability to correctly judge whether a video is real or AI-generated. 
In an online study (680 participants, 24,860 judgements), \textit{human-generated} suggestions raised accuracy on generated video (+6.7 pp), more so on hard videos, but lowered it on real video (-4.5 pp).
Most of the impact was due to a shift towards answering ``AI-generated'' rather than better discrimination between fake and real videos. 
On the other hand, suggestions from two \textit{automated} detectors produced no reliable benefit, while delaying the appearance of suggestions reduced engagement without removing the bias. 
We conclude that \textit{verdict-free assistance} does not leave judgement intact, as the concept of suggestions itself can increase user suspicion. Deployable assistance requires detectors that rarely flag authentic footage, and proof that user sensitivity is improved.
\end{abstract}

\keywords{AI-generated video, deepfakes, human-AI collaboration, user agency, authenticity judgement}

\input{sections/01-introduction}
\input{sections/02-related-work}

\input{sections/03-copilot}
\input{sections/04-method}
\input{sections/05-findings}

\input{sections/06-discussion}
\input{sections/07-conclusion}

\bibliographystyle{ACM-Reference-Format}
\bibliography{References/references}

\clearpage
\appendix
\counterwithin{figure}{section}
\counterwithin{table}{section}
\input{sections/08-appendix}

\end{document}

%% file: sections/01-introduction.tex
\section{Introduction}

In 2015, a show on German national television played a clip of the then Greek finance minister Yanis Varoufakis hypothetically talking about how Greece should default on its debt while making an offensive gesture towards Germany.
Days later, the German comedian Jan B\"ohmermann claimed that this video was elaborately edited and part of a ruse to make it appear that Varoufakis insulted the German government~\citep{grimme-preis_neo_2016}.
The German media at the time did not know whether to trust the national broadcaster or a comedian who said the video was edited. The following day, ZDF, a public broadcaster, clarified that B\"ohmermann's show is satire~\citep{grimme-preis_neo_2016}.

\looseness=-1
A decade ago, such a hoax still required an elaborate edit and a professional production. Now, generative video models have removed these barriers. 
A rapidly increasing number of consumer-available tools such as Minimax H3 \citep{minimax2026h3} or Gemini Omni \citep{gemini_omni_2026}
can produce extremely convincing footage of everyday scenes from a text prompt.
Studies of manipulated and generated videos show that \textit{viewers} struggle to tell synthetic videos from authentic recordings~\citep{kobis_fooled_2021,shi_perceived_2026}. This is becoming a severe societal threat, as fabricated videos can manipulate public opinion and undermine trust in institutions and individuals~\citep{chesney_deepfakes_2019}. A parallel risk is when a real video is claimed to be AI-generated, casting doubt on authentic footage, weakening its value as evidence~\citep{rini_deepfakes_2020,fallis_epistemic_2021,chesney_deepfakes_2019}.

\begin{figure}[htbp]
  \centering
  \includegraphics{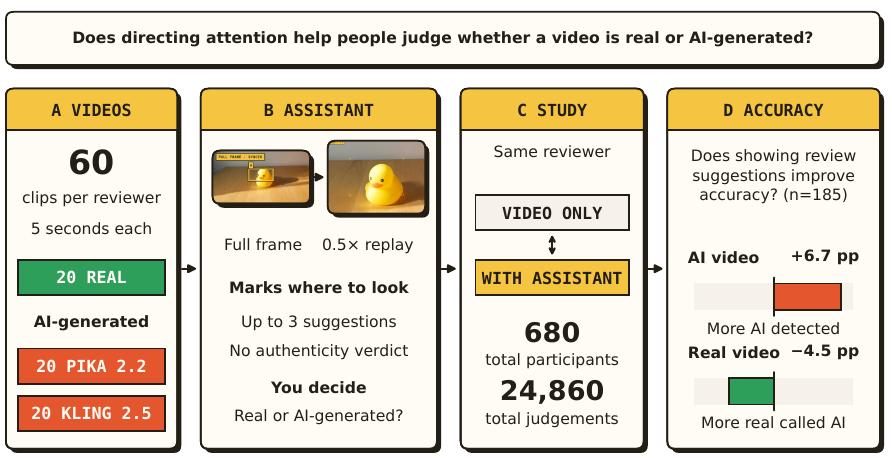}
  \Description{A top panel asks whether directing attention helps people judge whether a video is real or AI-generated.
  Four cards below connect the video set, the assistant, the full study and the primary accuracy findings.
  The video card shows the assigned set of 20 real, 20 Pika-generated and 20 Kling-generated clips.
  The assistant marks regions and moments for closer inspection, while the reviewer decides whether the video is real or AI-generated.
  The study card shows the aided and unaided trial design and totals of 680 participants and 24,860 judgements across all study arms.
  Two aligned accuracy bars show the aided-minus-unaided change in percentage points for always-visible human suggestions.
  The gain on AI video means more AI is detected, while the loss on real video means more real clips are called AI-generated.}
  \caption{\textbf{Study overview.}
  Reviewers judge balanced sets of 60 real, Pika- and Kling-generated five-second clips, with or without review suggestions.
  Full-study totals comprise 680 respondents and 24{,}860 judgements, including all arms and partial sessions.
  }
  \label{fig:overview}
\end{figure}

Several approaches have arisen in response to this urgent challenge.
First, regulations increasingly require legitimate providers to include machine-readable marking or provenance information in AI-generated content \citep{euaiact2024,ca_sb942,cac2025labeling}.
Such information can enable automated identification when present and valid. Indeed, many social media platforms such as Instagram and Pinterest started applying an ``AI-generated" label on some content. 
However, open-weight video models such as MiniMax H3-Base can be deployed and modified independently, making provider-enforced provenance marking nearly impossible to ensure \citep{minimax2026h3}. This creates the need for complementary detection approaches that do not depend on embedded provenance information or voluntary disclosure.
While content-based detectors of AI-generated videos exist, their performance can deteriorate on videos produced by generators absent from their training data \citep{ni_genvidbench_2026}.
Moreover, opaque detector verdicts may encourage viewers to defer to the model when its prediction conflicts with their own judgement \citep{harris_ai_2024}.

\looseness=-1
To preserve human agency, we build an assistant that supports the viewer's own judgement on the video's authenticity. \citet{harris_ai_2024} describes this as the preservation of epistemic autonomy, i.e., the viewer's capacity to reach a judgement of their own.
In this work, we design and test an \emph{AI-detection Assistant} which highlights spatio-temporal areas in the video which the user may wish to inspect more closely, but withholds any verdict, leaving the viewer to make their own authenticity judgement. 
The main goal of this work is to test the approach itself, i.e., whether directing human attention to potentially anomalous areas in the video improves authenticity judgements, both on AI-generated and real videos.  

\looseness=-1
We make the following contributions:
First, we develop a prototype for a verdict-free \emph{AI-detection Assistant} (Section~\ref{sec:copilot}), designed to preserve the user's epistemic autonomy. 
We then test the assistant's ability to assist the user in correctly identifying AI-generated videos in an online study with 680 participants, collectively contributing 24{,}860 judgements (Section~\ref{sec:method}). We test several assistance configurations, including human-generated and model-generated annotations, as well as the timing of the assistance (immediate, after the 1st watch, and after the 2nd watch). 
We find that highlighting anomalous areas in videos does improve users' ability to detect AI-generated videos, but it also results in a bias towards answering ``AI-generated'', reducing the accuracy on correctly identifying real videos. We find that the overall usefulness of such assistance depends on the likelihood of the video being AI-generated and on the level of realism of the videos.   

%% file: sections/02-related-work.tex
\section{Related Work}\label{sec:related}

\subsection{Synthetic Video as an Epistemic Threat}

Video and audio recordings have long served as evidence against which people can check claims about public events \citep{rini_deepfakes_2020}.
Recent developments in generative AI can threaten the reliability of recordings as evidence.
This threat is double-sided: first, generative AI allows people to fabricate recordings both easily and convincingly; second, the mere option of realistic fake recordings allows people to cast doubt and dismiss authentic recordings as synthetic \citep{chesney_deepfakes_2019}.
Together, these mechanisms can weaken the evidential value of videos \citep{fallis_epistemic_2021,harris_ai_2024} and severely impact the justice system and society as a whole.

An online study of 2{,}005 UK participants found that deceptive deepfakes can reduce trust in news on social media by increasing uncertainty \citep{vaccari_deepfakes_2020}.
Provenance information can also lower trust in individual media items, including honest content presented with incomplete or invalid provenance \citep{feng_examining_2023}.
More broadly, \citet{chesney_deepfakes_2019} describe risks to democratic institutions and electoral processes.

\looseness=-1
Viewers can struggle to tell manipulated and generated videos from authentic recordings \citep{kobis_fooled_2021,shi_perceived_2026}.
In one experiment, a brief warning about the harms of deepfakes did not significantly improve detection accuracy \citep{kobis_fooled_2021}.
Evidence for detection training is mixed.
Guided training improved identification of face-swapped deepfakes in one study \citep{tahir_seeing_2021}, whereas written guidance about visual artefacts produced no significant accuracy improvement in another \citep{somoray_providing_2023}.

Automated detectors for AI-generated video do not solve this issue as, to date, they are not reliable enough across the board. Specifically, cross-source and cross-generator evaluation on GenVidBench -- a benchmark for AI-generated video detection -- shows that detection models have significant difficulty generalising beyond their training sources \citep{ni_genvidbench_2026}.
\citet{harris_ai_2024} identifies an additional issue when using these models to improve trust. They argue that when a detector gives a judgement without an explanation, viewers may have to decide whether to trust its output over their own judgement. In such cases, the trust issue is just displaced from the video to the model. There is therefore a clear motivation to develop and test an explainable, verdict-free assistant. 

\subsection{Verdicts and Visual Assistance}

\looseness=-1
Assisting human judgement with model output is a well-studied problem in human-computer interaction (HCI) with known trade-offs, e.g., \emph{explanations} tend to raise acceptance of the model's predictions even in situations where they are incorrect \citep{bansal_does_2021}, while interventions aimed at \emph{increasing cognitive engagement} can reduce over-reliance, but can reduce efficiency \citep{bucinca_trust_2021, lai_towards_2023}. 
The simplest form of assistance is providing the user with the model's own judgment. For example, \citet{groh_deepfake_2022} assessed whether giving viewers a model's authenticity prediction helped them identify videos containing manipulated faces. In their experiment, participants first judged each video themselves, then saw the model's prediction, and were given the chance to change their response. Among recruited participants, the proportion of correct judgements increased from 66\% to 73\%, but fell by an average of 2.7 percentage points for videos where the model was wrong or uncertain. A similar pattern was observed for users of a mixed-initiative, i.e., combining human knowledge and automation, fact-checker, who tended to follow the model even when it was wrong \citep{nguyen_believe_2018}.

\looseness=-1
Another form of assistance, which can be verdict-free, relies on identifying and presenting to the user ``evidence" of the video's potential lack of authenticity. For example, \citet{boyd_value_2023} compared presenting viewers with the detector's verdict, and showing them a visual signal---class-activation maps---when examining images of generated faces.
Class-activation maps highlight the image regions that weigh most in the detector's decision, so they can be considered as providing the user an explanation for the model's verdict. In this case, the research found that showing the verdict produced a small improvement in accuracy, while the maps added no further improvement, alone or alongside the verdict. \citet{katsaounidou_news_2020} found more mixed results. 
They examined whether the use of visual forensic algorithms helps people judge correctly whether a conventionally (not AI) edited image has been manipulated. They found improved accuracy in a small, guided study with experts, but lower overall accuracy after assistance in a larger online sample of mixed expertise without equivalent supervised training.

Improving accuracy and maintaining the user's sense of independent judgment are therefore independent and not always complementary goals. Assistance can, however, speed up review without reducing accuracy. \citet{lindvall_rapid_2021} presented an aid to help pathologists in cancer assessments. Their aid showed the pathologists several review regions per section, but did not show a verdict, and the pathologist alone determined whether a tumour is present. Participants, who received training on the interaction and on the model's capabilities, managed to reduce their review times while maintaining their accuracy, despite the model, on its own, performing worse than the pathologists alone.

These works highlight how non-trivial providing human judgment assistance can be. As this work's primary goal is research, and not the development of a ready-to-use tool, we prioritise users' agency and do not provide model judgment in any of the conditions. Instead, we focus on asking whether highlighting areas with anomalies within the videos can help improve human judgment of the videos' authenticity, while preserving their agency.

%% file: sections/03-copilot.tex
\begin{figure}[tbp]
  \centering
  \includegraphics[width=0.9\textwidth]{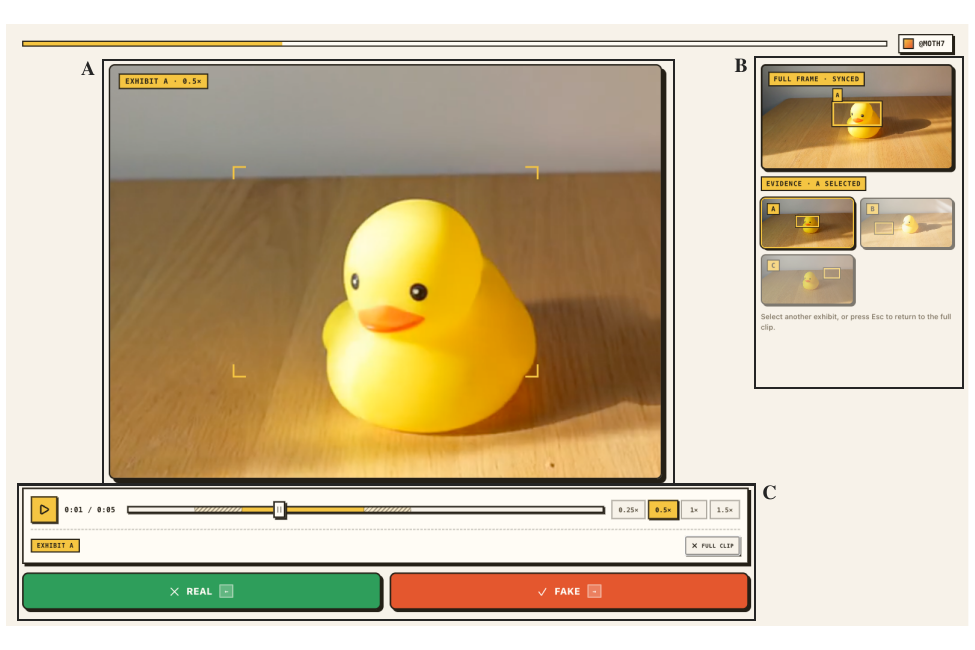}
  \Description{A desktop video-review interface shows a zoomed duck clip, a synchronised full-frame view, three thumbnails, playback controls, and real and fake buttons.}
  \caption{The AI-detection Assistant interface. The assistant provides focused replay (A), a synchronised overview with up to three suggestions (B), and reviewer-controlled playback and judgements (C).}
  \label{fig:copilot-interface-overview}
\end{figure}

\section{The Design and Development of the AI-detection Assistant}\label{sec:copilot}

\looseness=-1
Below, we detail the design and development of our AI-detection assistant, aimed at assisting users in the detection of AI-generated videos by highlighting anomalous spatio-temporal areas of the videos, i.e., places and times where there is a potential anomaly. These can be obvious anomalies, such as a ball changing colour unexpectedly, or more subtle ones like water not flowing quite like it should. We note that the tool was designed for research purposes and not as a product. 
Following the guidelines from prior work \citep{lindvall_rapid_2021, harris_ai_2024} we developed simple design requirements for the interface: 
\begin{enumerate}[topsep=0pt]
    \item The assistant should aim to direct the reviewer's attention to inspectable evidence without supplying an explicit authenticity verdict (DR1).
    \item The reviewer should be able to decide whether and how to engage with suggestions and be able to disengage from them at any time (DR2).
    \item The interface should allow the reviewer to see an overview of the video before their attention is directed to any focused detail (DR3). 
    \item The reviewer should be able to maintain their orientation within the video (DR4).  
    \item Assistance should be restricted to a small number of candidate regions (DR5). 
\end{enumerate}

Figure~\ref{fig:copilot-interface-overview} shows a screenshot of the desktop review interface.
A reviewer can play, pause and replay each video (panel A) and receive assistance with up to three review suggestions (in panel B), before deciding whether the video is real or AI-generated, i.e., fake (panel C).
Panel B shows the full-frame view alongside up to three review-region suggestions. Within this panel, the suggested review area is marked within the complete frame so that the reviewer can orient it in the video's context (DR4). The lettered thumbnails below the overview show the available suggestions  (referred to as `exhibits') and let the reviewer choose which to inspect. Suggestions are identified only by letters, without any judgment on the type of anomaly they may contain (DR1). When a reviewer clicks on one of the suggestions, the main player in panel A zooms in on its spatial region and replays the suggestion's active temporal range with half a second buffer of context on either side.
The reviewer can move between suggestions or close the suggestion to restore the full video (DR2). 
The interface has a responsive layout which adapts to smaller displays. A website hosting the interface is available at \url{https://looking-for-trouble.pages.dev/}. 

%% file: sections/04-method.tex
\section{Experiment Protocol and Data}\label{sec:method}

Our assistive interface was created to help us answer our main research question: Can highlighting anomalous regions improve people's ability to correctly identify AI-generated videos? 

To answer this question, we need to separate two conditions: 
\begin{enumerate}
    \item What is the level of improvement achievable when the suggestions are always correct? (C1) 
    \item What is the level of improvement achievable when the suggestions may sometimes be incorrect? (C2) 
\end{enumerate}

\looseness=-1
The first condition represents the ceiling, or upper bound, for this type of assistance and is important for research purposes, as it is independent of any specific AI-generated video detector capabilities. The second represents the level of improvement we can expect if we deploy such a tool with a contemporary detector, as is important for more practical implications. 
We evaluate both conditions via an online study in which we collected participants' video authenticity judgments using the assistive interface, with each participant watching up to 60 five-second videos.

\subsection{Data, Annotations, and Participants}
\label{sec:data_anno}

\paragraph{The Videos.} \looseness=-1
For privacy and ethical reasons, we choose not to include videos containing people in this study. Instead, we focused on videos containing ``physical scenes'' -- videos presenting a physical phenomenon, including movement of objects, flow of liquids and smoke, and similar phenomena. 
60 \emph{real} videos were taken from \citet{motamed2026generative}, each showing a distinct scene, as source material. 
For each source scene, we generated one or two corresponding AI-generated videos using a text description and the first frame of the real video as inputs to Pika~2.2~\citep{pika_labs_pika_2025} and/or Kling~2.5~\citep{kling_kling_2025}.
The final stimulus set comprised 60 \emph{video families}, each containing two videos of the same scene. 
For 20 families, we retained the real video and a corresponding Pika-generated video; for another 20, we retained the real video and a corresponding Kling-generated video. For the remaining 20 families, we retained a Pika-generated video and a Kling-generated video, excluding the real source video from this set. 
This yielded 120 videos: 40 real, 40 Pika-generated, and 40 Kling-generated. 
All videos were 5 seconds long. 
No participant was asked to judge more than 1 video from each family, meaning they did not see the same scene twice, and sets were always balanced such that they contained 20 real, 20 Pika-generated and 20 Kling-generated videos. Participants were told that some videos are AI-generated and some are real, but they were not made aware of the ratio.

\paragraph{Anomaly highlighting.} \looseness=-1
To provide review suggestions for the two conditions set above (C1, C2), we used two distinct sources of annotations. 
For C1, where we want review suggestions to be as good as possible, we used manual annotations. These were created by one of the authors, and reviewed by a second author. Overall, 1,139 anomalies were manually identified and annotated in the generated videos. For each, the annotation was a spatio-temporal `tube' that follows the anomaly across the video. Annotated anomalies were ranked by their duration, with the longest-lasting anomalies ranked first. The viewer was shown the top 3 anomalous regions (or fewer, if the video had fewer than 3 anomalies overall). 
To ensure that the mere presence of annotations does not reliably identify generated videos,
we also needed to generate review suggestions for real videos. 
These were also created manually, identifying plausible areas such as those with fast movement, or areas where the \emph{generated} video had an anomaly, as areas for review. 

\looseness=-1
For C2 -- where we aim to test the level of assistance under realistic conditions -- review suggestions were generated by a model attempting to identify the same spatio-temporal tubes that the human annotator created. 
Models are able to suggest up to 3 review regions per video, and they are all shown to the reviewer under C2 assistance. 
We tested assistance with two models, a ``Bounding-Box Predictor'' model with 17\% recall, and a ``Patch Decoder'' model with 34\% recall; the recall is measured by comparing with human annotations under a loose overlap rule
(at least 50\% temporal and 10\% spatial overlap). 
As we were not able to find existing models that predict the correct annotation structure (i.e., spatial-temporal tubes), we trained these models ourselves, based on established approaches. 
Appendix~\ref{app:models} outlines both models.

\begin{figure}[t]
  \centering
  \includegraphics{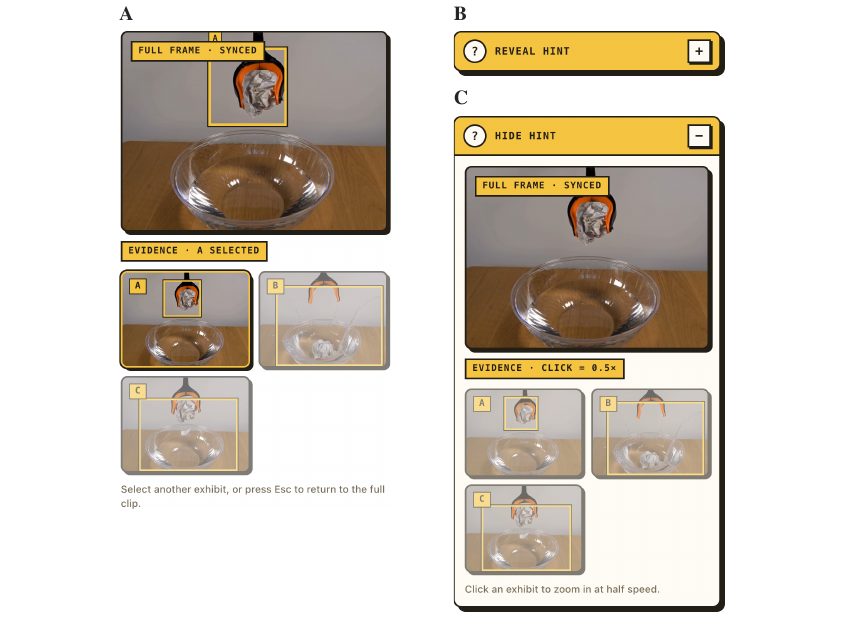}
  \Description{Three original interface captures show suggestion availability.
  Panel A shows the full-frame overview and three suggestion thumbnails without a reveal control, with suggestion A selected.
  Panel B shows the closed Reveal hint card.
  Panel C shows the opened Hide hint card with the overview and suggestion thumbnails.
  Timed presentation automatically opens the same card.}
  \caption{Always-visible suggestions appear from the start (A).
  On-request presentation uses a closed card (B) that the reviewer can open (C).
  Timed presentation opens the same card (C) after six or ten seconds of watched playback.}
  \label{fig:copilot-presentation-modes}
\end{figure}

\paragraph{Assistance Timing.}
In addition to varying the source of the review suggestions, we tested the impact of showing the review suggestions at different times. This included 4 conditions: 
\begin{enumerate}
    \item always on -- suggestions are shown in Panel B (see \Cref{fig:copilot-interface-overview});
    \item 6-second delay -- suggestions are shown after 1 viewing of the video;
    \item 10-second delay -- suggestions are shown after 2 viewings of the video;
    \item on request -- suggestions are only shown if the user requests them. 
\end{enumerate} \looseness=-1
This is to test whether allowing the reviewer to start forming an independent judgment prior to revealing the review suggestions can improve (or worsen) the assistance. See \Cref{fig:copilot-presentation-modes} for an illustrative screenshot of these presentation modes. 

\paragraph{Study Participants.}
The user study was conducted fully online. Recruitment was conducted via personal networks and mailing lists (yielding 72\% of participants), as well as a promoted post on Reddit (yielding 28\% of participants). Recruitment targeted English-speaking adults aged 18 or older. Participants were volunteers and received no guaranteed reward; however, to encourage participation, we carried out two randomised prize draws, each for a \pounds100 Amazon voucher.  All participants who completed judgments for a full 60-video set were eligible to enter one of the draws, which required only entering their email address. No personal or demographic information was collected from participants. The study was approved by the University of Cambridge Department of Engineering Ethics Review Board. 

753 participants entered the study, of whom 680 participants submitted at least one judgment and entered the analysis, providing a combined 24,860 judgments. 591 participants completed at least one aided and one unaided trial, and 332 participants finished the full session of 60 trials.

\subsection{Experimental Protocol.}

When a participant starts, we assign them a 60-video set to review and a presentation mode (e.g., always on, 6-second delayed), which stays fixed throughout their session. We assign both aided and unaided trials to each participant so that the analysis can compare conditions within participants.
Throughout the experiment, we have tested two primary conditions (>150 participants), four secondary conditions (>50 participants), and two more exploratory conditions (<50 participants) based on research priorities; these conditions are shown in \Cref{tab:conditions}.
\begin{table}[h]
\caption{The ``number of participants'' / ``aided judgments collected'' for each of the experimental conditions. Primary conditions are in bold, and exploratory conditions are in grey. Parenthesised cells are excluded from analysis due to low counts.}
  \label{tab:conditions}
  \centering
  \begin{tabular}{lrrrr}
    \toprule
    Suggestions source $\downarrow$ \& timing $\rightarrow$ & Always on & 6-sec delay & 10-sec delay & On request \\
    \midrule
    Manual annotations (C1) & \textbf{188 / 3,199} & 52 / 931 & \textbf{157 / 2,932} & \textcolor{gray}{15 / 252} \\
    Bounding Box model (C2) & 61 / 1,228 & --- & --- & \textcolor{gray}{21 / 559} \\
    Patch Decoder model (C2) & 83 / 2,442 & \textcolor{gray}{(2 / 67)} & 76 / 2,506 & \textcolor{gray}{(3 / 44)}  \\
 \bottomrule
\end{tabular}
\end{table}

The primary conditions we tested were always visible and 10-second delayed assistance with human-created annotation (C1). The 6-second delay was tested as a secondary condition. Participants who were assigned these conditions completed half of the trials with unaided judgments and half with aided judgments, in random order. 
Assistance with model-generated annotations (C2) was tested as a secondary condition, testing the two models with suggestions always visible, and the Patch Decoder (the better AI-generated video detector) with 10-second delayed assistance as well. 
Here, participants received more aided trials, with non-aided trials ranging from 0 (63 participants), to 18 (183 participants). 
`On request' assistance was tested as an exploratory condition for both manual annotation and the Bounding Box Model. 
In all cases, assistance was given for both AI-generated and real videos. 

\paragraph{Demo and Training.}
At the beginning of the study, participants are shown a demo of the interface and get a ``warm-up" session, in which they receive feedback about their judgment, i.e., whether they were correct or not. This is to help them understand that the mere presence of the box does not indicate the video is fake. Participants receive feedback for the first 12 trials when shown only manual annotations, and for the first nine trials when shown model annotations. This data is not excluded from the final analysis and the feedback does not impact the judgments themselves.

\paragraph{Data collected} \looseness=-1
In addition to recording participants' judgments and the conditions they were assigned, we record how long each participant spends reviewing each video and how they interact with the suggestions, including which suggestions they open and interact with and for how long. We also record the device used for the study, i.e., desktop or mobile. 

\subsection{Data Analysis Methodology}
\label{sec:analysis_method}

\looseness=-1
No participant judged the same video under both aided and unaided conditions, so assistance effects are estimated across participants. 
Naively, this can be done by calculating the difference between the mean accuracy between all aided and all unaided trials. 
However, this does not account for several effects that may be important, such as participants' skill or video difficulty. 
We therefore model trial-level correctness with logistic generalised linear mixed models (GLMMs) \citep{jaeger_categorical_2008-1}, fitted in R.
Fixed effects are assistance (aided vs unaided), generator (real / Kling / Pika) and their interaction, so the assistance effect is estimated separately for each generator, with adjustment for protocol version; participant and video random intercepts absorb differences in skill and difficulty.
Models are fitted separately for each condition (suggestion source x presentation mode) and include participants who completed the demo and training and have both aided and unaided judgements; aid-only participants enter the engagement analyses only. 
Between-condition differences are therefore \emph{descriptive}.

The model works on the log-odds scale; however, for interpretability of the results, we report the aided-minus-unaided differences in judgment accuracy in percentage points (pp). 
Participant and video intercepts are set to zero, 
representing a typical participant judging a typical video.
Lastly, protocol adjustments are averaged with equal weight on the logit scale. 
The ``deployed-mix estimate'' weighs real, Pika and Kling equally and corresponds to the true mix that the participant saw, while the ``class-balanced estimate'' assigns half the weight to real video.
We report pointwise Wald 95\% confidence intervals and Holm-adjusted $p$-values within related contrast families (suggestion source x presentation mode). 
Likelihood-ratio tests assess whether assistance effects vary across groups.

The difference in accuracy we measure has two distinct sources. 
Signal-detection analysis separates discrimination, or sensitivity change, $d'$, from response-shift bias, $c$ \citep{kobis_fooled_2021,batailler_signal_2022}.
A probit GLMM predicts whether a participant will answer ``AI-generated'' based on the true video class, assistance, and their interaction, with the same protocol adjustment and random intercepts \citep{decarlo_signal_1998}.
A higher $d'$ indicates better discrimination, while a decrease in $c$ indicates a greater tendency to answer ``AI-generated''.
Figure~\ref{fig:primary-results}C splits the accuracy change into sensitivity and response-bias contributions. It uses the probit model, so its total can differ slightly from panel A.

\paragraph{Engagement} Engagement is the share of a participant's aided trials on which a focused replay of a suggested region was opened, grouped as none, selective ($<$\nicefrac{1}{3}) or high ($\geq$\nicefrac{1}{3}). \Cref{tab:engagement-effects} refits the main specification within each level; a likelihood-ratio test on the assistance × level terms tests whether effects differ across levels.

\paragraph{Video difficulty analysis} \looseness=-1 To ask whether the assistance effect depends on how hard a video is, we estimate both quantities per video. Difficulty is determined by a video's unaided accuracy in the shared unaided pool, including every unaided judgement from participants who completed the demo and training section at the beginning of their session (563 participants, 8,962 judgements; median 70 per video). Because the same unaided judgements would otherwise enter both the difficulty estimate and the assistance effect, we split each video's unaided judgements at random into two halves: one half defines its difficulty, and the other is compared with the condition's aided judgements to give the per-video aided-minus-unaided difference. We repeat the split 200 times and average, so no judgement ever informs both axes (a leave-out correction \citep{esterman_avoiding_2010}). \Cref{fig:diff-results} groups videos into accuracy bins of at least ten videos and reports bin means with 95\% bootstrap intervals over videos.
\Cref{tab:engagement-difficulty} ranks videos by their unaided accuracy across all participants.

%% file: sections/05-findings.tex
\section{Findings}\label{sec:findings}

\subsection{Did Reviewers Engage with the Aid?}
\label{sec:engagment}

\begin{table}[htbp]
  \caption{Engagement with the suggestions among all always-visible participants ($n$ = 341). The engagement level is based on the share of a participant's aided trials on which a focused replay of a suggested region was opened.}
  \label{tab:engagement}
  \centering
  \begin{tabular}{lrr}
    \toprule
    Engagement level & $n$ & \% \\
    \midrule
    None & 100 & 29.3 \\
    Selective ($<\nicefrac{1}{3}$ of aided trials) & 98 & 28.7 \\
    High ($\geq\nicefrac{1}{3}$ of aided trials) & 143 & 41.9 \\
    \bottomrule
  \end{tabular}
\end{table}

One of our design requirements was that the viewer does not have to engage with the review suggestions (DR2), so we can start by asking to what extent viewers chose to engage with the suggestions. 
As reported in \Cref{tab:engagement}, if we consider the participants for whom the suggestions were always visible, 29\% did not engage, i.e., did not open any suggested review at all. Another 29\% engaged selectively, using the suggestion reviews in fewer than a third of their aided trials. The other 42\% engaged with suggestions more frequently, viewing suggestions in at least a third of the aided trials. The level of use of the aid was not impacted by the source of the suggestions (i.e., whether annotations were human (C1) or AI-generated (C2)).

Changing \emph{when and how} review suggestions become available significantly impacts the level of engagement. As shown in \Cref{tab:recorded-use}, delaying the availability of suggestions by 1 video watch (6-sec delay), reduces engagement nearly in half, from 33\% engagement with review suggestions to 20\%. 
Delaying it by an additional watch (10-sec delay) reduces the engagement by half again, to 10\%. In most of these trials, participants answered before the panel appeared (see \Cref{tab:recorded-use}). The lowest engagement, however, was for the \textit{On request} condition, where participants could see the suggestions at any time but needed to actively request them.

\begin{table}[tbp]
  \caption{Engagement with aid for always visible, timed, and on-request human-reference assistance.}
  \label{tab:recorded-use}
  \centering
  \renewcommand{\arraystretch}{1.15}
  \setlength{\tabcolsep}{3pt}
  \begin{tabular}{rrrr}
    \toprule
    Presentation & Judgements & Panel revealed & Focused replay \\
    \midrule
    Always visible & 3,196 & 3,196 (100\%) & 1,047 (32.8\%)  \\
    Reveal after 6 s & 931 & 683 (73.4\%) & 187 (20.1\%)  \\
    Reveal after 10 s & 2,926 & 1,188 (40.6\%) & 307 (10.5\%) \\
    On request & 252 & 39 (15.5\%) & 13 (5.2\%) \\
    \bottomrule
  \end{tabular}
\end{table}

\begin{figure}[!htbp]
  \centering
  \includegraphics[width=\textwidth]{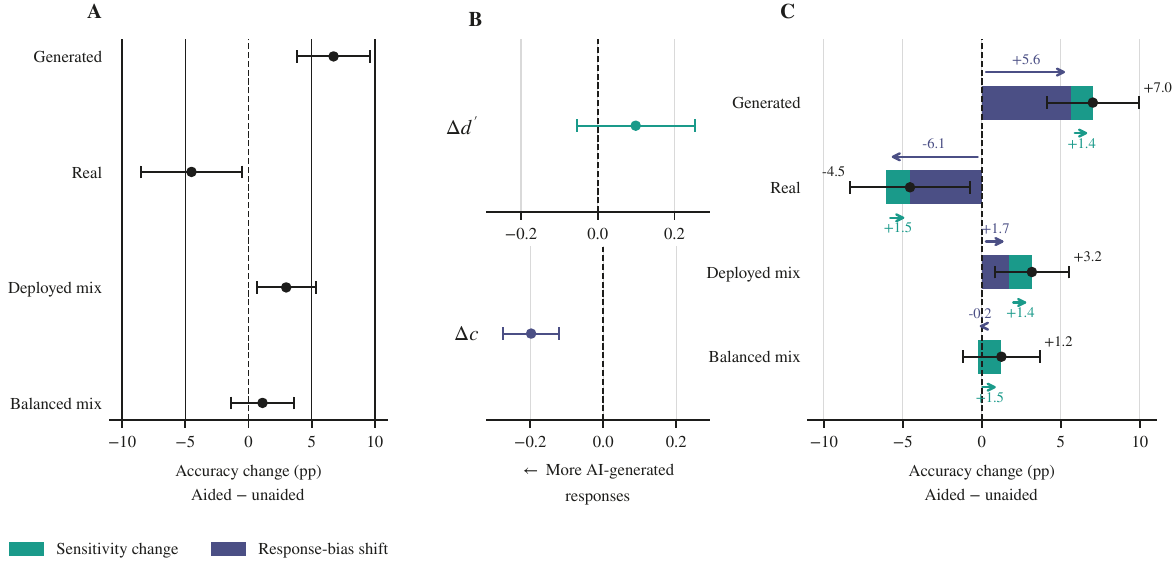}
  \Description{Panel A plots aided-minus-unaided accuracy effects with horizontal 95\% confidence intervals for generated video, real video, the deployed mix and an estimate for a 50-50 AI-generated-real balanced mix. The AI-generated and the mixed is above zero, the real is below and the balanced crosses the line.  
  Panel B plots changes in sensitivity and response bias on separate axes.
  The sensitivity interval crosses zero and the response-bias interval lies below zero.
  Panel C shows how the accuracy change predicted by the signal-detection model decomposes into these two components.}
  \caption{\looseness=-1 Aid impact on viewers' judgment accuracy, for always visible human-reference assistance, based on 6,295 judgements from 185 participants. Panel A compares conditional aided-minus-unaided accuracy differences for generated video, real video, the deployed source mix and an estimate for a 50-50 AI-generated-real class balanced mix.
  Panel B compares changes in sensitivity $d'$ and response bias $c$, where a negative change in $c$ indicates a shift towards answering AI-generated.
  Panel C shows how the accuracy change predicted by the signal-detection model decomposes into these two components.
  All panels report pointwise 95\% confidence intervals.}
  \label{fig:primary-results}
\end{figure}

\subsection{Did the aid improve detection accuracy?}

All participants saw a moderately difficult mixed video set, containing \nicefrac{2}{3} AI-generated videos and \nicefrac{1}{3} real physical scenes. The unaided accuracy across the 3,099 unaided judgements was 71.7\%. Within our experiments, the most helpful configuration overall was the always-on, human-reference assistant, which improved participant accuracy over our imbalanced set by +3.0\,pp, 95\% CI $[+0.7, +5.3]$, $p = 0.012$.

\looseness=-1
However, the full picture in the C1 setting is more complex. Unaided, participants were slightly better at identifying real videos compared to AI-generated ones, with an accuracy of 75.1\% for the former and 70.0\% for the latter. 
The aid flips that, making participants more accurate at detecting AI-generated videos, \emph{but} less accurate on real videos. Specifically, for the always-on, human-reference configuration, based on the GLMM-conditional estimates, participants gained a statistically significant +6.7\,pp in accuracy on generated videos (95\% CI $[+3.8, +9.6]$, $p < 0.001$). On real videos, however, participants lost 4.5\,pp compared to unaided accuracy (95\% CI $[-8.5, -0.5]$, $p = 0.028$). We note these numbers, which account for conditions such as participant skill (see \Cref{sec:analysis_method}), are not far, for this condition, from the raw accuracy changes (i.e., estimated unconditionally without GLMM), which are +6.9\,pp for generated videos and -4.4\,pp for real ones. 

\looseness=-1
This flip can be better understood by decomposing the impact of the aid into two components -- a genuine \textit{improvement in sensitivity} (i.e., the ability to differentiate between AI-generated and real videos) and a \textit{response bias} (i.e., generally becoming more suspicious and answering ``AI-generated'' more frequently). 
Figure~\ref{fig:primary-results} visualises how these effects combine for AI-generated videos, real videos, and the deployed mix, in the always visible human-reference condition. It also contains an \emph{estimate} of the effect on a class-balanced mix, where the response bias is essentially nullified (+1.1\,pp, 95\% CI $[-1.3, +3.6]$, $p = 0.376$).

\looseness=-1
Another way to explore this decomposition is to look at how these components change depending on the level of engagement with the aid. For this analysis, we pooled together all the ``always-visible'' setting participants (from all three reference sources). The results are shown in \Cref{tab:engagement-effects}. We can notice several findings. First, participants who did not engage with the aid at all had no statistically significant change compared to the non-aided conditions, neither for AI-generated videos nor for real videos. Merely having suggestions available had no clear effect.
Second, the response-bias shift, $\Delta c$, grows with engagement (the interaction test confirms that effects differ across levels), and so does the loss on real videos: from $-$2.5\,pp (95\% CI $[-8.1, +3.0]$) for selective ($<$\nicefrac{1}{3}) engagement to $-$6.7\,pp (95\% CI $[-11.7, -1.6]$) for higher engagement.
The payoff for higher engagement does not seem high. High-engagement participants gained more on AI-generated videos, 7.3\,pp (95\% CI $[+3.5, +11.0]$) compared to 4.6\,pp (95\% CI $[+0.8, +8.4]$) for the Selective group, but they also lost more on real videos. Overall, both groups achieved a similar lift, which was not statistically significant among these pooled participants: 2.2\,pp (95\% CI $[-1.0, +5.4]$) for the Selective group and 2.6\,pp (95\% CI $[-0.4, +5.6]$) for high engagement. This suggests that selective use might be the most promising strategy, as it reaches a similar overall lift at a smaller cost on real videos. We note that these results should be interpreted qualitatively, due to the mixing of annotation sources.

\begin{table}[t]
  \small
  \setlength{\tabcolsep}{3pt}
  \caption{Aid effects by engagement level, always-visible participants (all three annotation sources pooled, $n=267$).}
  \label{tab:engagement-effects}
  \resizebox{\linewidth}{!}{%
  \begin{tabular}{@{}lrrrrrr@{}}
    \toprule
    Engagement & $n$ & Generated & Real & Deployed mix & $\Delta d'$ & $\Delta c$ \\
    \midrule
    None & 75 & $-$0.3 [$-$4.8, +4.2] & +2.7 [$-$3.4, +8.8] & +0.7 [$-$3.0, +4.4] & +0.03 [$-$0.23, +0.29] & +0.03 [$-$0.10, +0.16]  \\
    Selective ($<1/3$) & 80 & +4.6 [+0.8, +8.4] & $-$2.5 [$-$8.1, +3.0] & +2.2 [$-$1.0, +5.4] & +0.03 [$-$0.18, +0.24] & $-$0.11 [$-$0.22, $-$0.01]  \\
    High ($\geq 1/3$) & 112 & +7.3 [+3.5, +11.0] & $-$6.7 [$-$11.7, $-$1.6] & +2.6 [$-$0.4, +5.6] & +0.04 [$-$0.16, +0.23] & $-$0.28 [$-$0.38, $-$0.18]  \\
    \bottomrule
  \end{tabular}}
  \par\smallskip
  \footnotesize{Engagement is fraction of aided trials with a focused replay. Accuracy changes (pp) from the logit GLMM; $\Delta d'$ and $\Delta c$ from the probit GLMM; 95\% Wald CIs; Aid\,$\times$\,level interaction: accuracy LRT $\chi^2(4)=13.8$, $p=.008$; SDT LRT $\chi^2(4)=15.2$, $p=.004$.}
\end{table}

\subsection{Does the aid help more with difficult videos?}

\begin{figure}[!htbp]
  \centering
  \includegraphics[width=0.825\textwidth]{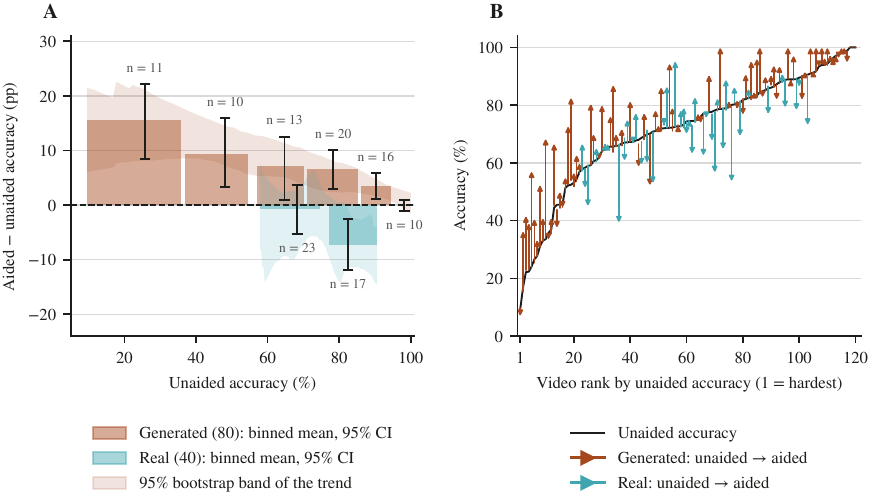}
  \Description{Two-panel figure for always-visible human-reference assistance. Panel A plots mean aided-minus-unaided accuracy over video-difficulty bins, with 95\% bootstrap intervals and lowess uncertainty bands. The hardest generated bin gains +15.5 percentage points (95\% CI +8.5 to +22.2), while the easiest generated bin has no detectable mean change. Panel B ranks the 120 videos by unaided accuracy and shows an arrow from each video's unaided accuracy to its aided accuracy. Rust denotes generated videos and teal denotes real videos.}
  \caption{Per-video assistance effects for always visible, human-reference annotations (188 participants; 120 videos). Each video's unaided accuracy is estimated from one random half of the shared unaided pool and its assistance effect from aided trials against the other half, averaged over 200 splits (median 70 unaided and 26 aided judgements per video). (A) Shows the Aided-minus-unaided accuracy by unaided accuracy, binned. Bars give the mean effect over the videos in each accuracy range, spanning the range those videos occupy, with 95\% bootstrap CIs over videos; n is the number of videos per bin; shading is the 95\% bootstrap band of a lowess trend through the per-video estimates. (B) Shows the change in accuracy per-video, ranked from hardest to easiest.}
  \label{fig:diff-results}
\end{figure}

The difficulty level of the videos in the set, indicated by the unaided accuracy, varies from easy (i.e., all or almost all participants judged it correctly with no assistance) all the way to hard (i.e., participants' unaided accuracy was below 50\% -- random guessing). This is often driven by the presence, or lack thereof, of an easy-to-detect anomaly, such as a discontinuity in the video or an unexpected colour change. It stands to reason that for videos that are easy, participants will not need the aid. As high unaided accuracy also creates a ceiling to the level of lift aid possible, e.g., if the unaided accuracy is 98\%, at most the aid can lift by 2\,pp.

\looseness=-1
\Cref{fig:diff-results} shows how assistance benefits vary with video difficulty in the always-visible human-reference condition. 
For the 10 easiest AI-generated videos, with unaided accuracy above 95\%, there was no detectable average improvement ($+0.0$\,pp, 95\% CI $[-1.1, +0.9]$).
Average gains were larger in the harder video bins: +3.6\,pp (95\% CI $[+1.0, +5.9]$) at 86--94\% unaided accuracy, +6.7\,pp $[+3.0, +10.1]$ at 71--85\%, +7.1\,pp $[+0.9, +12.6]$ at 57--70\%, +9.4\,pp $[+3.4, +16.0]$ at 37--54\%, and +15.5\,pp $[+8.5, +22.2]$ for the 11 hardest videos (10--36\%). However, we found no evidence of a monotonic relationship between difficulty and assistance effects on the log-odds scale below the ceiling (Spearman $\rho = 0.00$, $p = 0.99$). This pattern is compatible with an approximately constant odds-scale effect producing different percentage-point gains at different baseline accuracies, particularly near the ceiling. Benefits also varied substantially across individual videos (\Cref{fig:diff-results}B). Among the 21 hardest generated videos, 17 improved, with changes ranging from $-6$ to +35\,pp.
Within this subset, we found no statistical evidence of a monotonic relationship between difficulty and percentage-point gain ($\rho = -0.17$, $p = 0.45$).

\looseness=-1
For real videos, the pattern differed. 
Among the 17 easier videos (77--91\% unaided accuracy), assistance reduced accuracy by an average of $-$7.2\,pp (95\% CI $[-11.9, -2.6]$), with 12 videos showing declines, making the users unnecessarily suspicious.
For harder real videos, changes varied in direction, with 12 videos improving and 11 declining. The average change was $-0.7$\,pp (95\% CI $[-5.3, +3.7]$), providing no evidence of an overall improvement or decline in this group.

\begin{table}[t]
  \centering
  \small
  \setlength{\tabcolsep}{5pt}
  \caption{Engagement with the suggestions by video difficulty, always-visible participants ($n = 289$).}
  \label{tab:engagement-difficulty}
  \begin{tabular}{llccc}
    \toprule
    \multicolumn{2}{c}{Unaided accuracy (\%)} & Videos & Trials & Replay opened (\%) \\
    \midrule
    \multicolumn{5}{l}{\emph{Generated video}} \\
    & 9--35 & 12 & 672 & 38 [35, 41] \\
    & 43--54 & 10 & 542 & 36 [33, 40] \\
    & 57--70 & 13 & 756 & 31 [28, 33] \\
    & 70--85 & 18 & 974 & 28 [24, 31] \\
    & 85--95 & 17 & 992 & 17 [14, 21] \\
    & 96--100 & 10 & 562 & 11 [7, 16]  \\
    \addlinespace
    \multicolumn{5}{l}{\emph{Real video}} \\
    & 57--75 & 21 & 1,156 & 38 [35, 42] \\
    & 75--91 & 19 & 1,099 & 33 [31, 36] \\
    \bottomrule
  \end{tabular}
  \par\smallskip
  \footnotesize{Brackets are 95\% bootstrap intervals over videos.}
\end{table}

Video difficulty played a part in how much viewers engaged with the aid suggestions. As reported in \Cref{tab:engagement-difficulty}, for always visible annotation from all sources, the most difficult generated videos received the highest engagement (Spearman $\rho = -0.82$, $p < .001$). 
This pattern also holds within each source, with hardest vs easiest third of generated videos: 41\% vs 16\% for human-reference, 35\% vs 9\% for the bounding-box model and 33\% vs 15\% for the patch decoder model. 
Interestingly, for an equivalent unaided accuracy range, participants engaged with the aid more when viewing real videos. 
This may be because the acts of confirming a fake video and denying it are not symmetrical. 
As a viewer, once you notice a convincing anomaly, if one exists, within the video, you can confidently declare the video as fake. 
The lack of such a visible anomaly, however, does not give equal confidence that the video is real. 

Video difficulty analysis for other conditions can be found in the appendix (\Cref{app:per-video}).

\begin{table*}[t]
  \centering
  \footnotesize
  \setlength{\tabcolsep}{2.5pt}
  \caption{Exploratory changes in accuracy and signal-detection parameters across suggestion sources and presentation modes. Effects compare aided with unaided judgements.}
  \label{tab:exploratory-by-class}
  \resizebox{\linewidth}{!}{%
  \begin{tabular}{@{}lcccccc@{}}
    \toprule
    & & \multicolumn{3}{c}{Accuracy change (pp)} & Sensitivity change & Response-bias shift \\
    \cmidrule(lr){3-5} \cmidrule(lr){6-6} \cmidrule(lr){7-7}
    Comparison & $n$/judgements & Generated & Real & Deployed mix & $\Delta d'$ & $\Delta c$ \\
    \midrule
    \multicolumn{7}{l}{\emph{Model suggestions, always visible}} \\
    Bounding-box predictor & 59/1,983 & +2.9 [$-$2.2, +7.9] & $-$4.7 [$-$11.9, +2.5] & +0.3 [$-$3.8, +4.5] & $-$0.04 [$-$0.32, +0.25] & $-$0.11 [$-$0.26, +0.03] \\
    Patch decoder & 56/2,153 & +1.2 [$-$4.0, +6.4] & +1.7 [$-$5.7, +9.1] & +1.4 [$-$2.9, +5.6] & +0.08 [$-$0.21, +0.36] & +0.02 [$-$0.13, +0.16] \\
    \addlinespace
    \multicolumn{7}{l}{\emph{Human-reference presentation}} \\
    Always visible & 185/6,295 & +6.7 [+3.8, +9.6] & $-$4.5 [$-$8.5, $-$0.5] & +3.0 [+0.7, +5.3] & +0.10 [$-$0.06, +0.25] & $-$0.20 [$-$0.27, $-$0.12] \\
    Reveal after 6 s & 52/1,853 & +10.1 [+4.7, +15.4] & $-$12.5 [$-$19.9, $-$5.0] & +2.6 [$-$1.8, +6.9] & $-$0.08 [$-$0.37, +0.21] & $-$0.37 [$-$0.52, $-$0.23] \\
    Reveal after 10 s & 153/5,855 & +4.5 [+1.7, +7.4] & $-$5.0 [$-$9.1, $-$0.9] & +1.4 [$-$1.0, +3.7] & +0.01 [$-$0.15, +0.17] & $-$0.16 [$-$0.24, $-$0.08] \\
    \addlinespace
    \multicolumn{7}{l}{\emph{Patch-decoder presentation}} \\
    Always visible & 56/2,153 & +1.2 [$-$4.0, +6.4] & +1.7 [$-$5.7, +9.1] & +1.4 [$-$2.9, +5.6] & +0.08 [$-$0.21, +0.36] & +0.02 [$-$0.13, +0.16] \\
    Reveal after 10 s & 39/1,588 & +5.0 [$-$1.6, +11.5] & $-$3.7 [$-$12.2, +4.7] & +2.1 [$-$3.1, +7.3] & +0.02 [$-$0.31, +0.34] & $-$0.13 [$-$0.29, +0.03] \\
    \bottomrule
  \end{tabular}}
  \par\smallskip
  \begin{minipage}{\textwidth}\footnotesize
    $n$/judgements gives the number of participants and the number of aided and unaided judgements within each condition. Accuracy effects from each condition's mixed logistic model with participant and video random effects. $\Delta d'$ and $\Delta c$ are from the matching probit model on the same judgements. A negative $\Delta c$ indicates a shift towards answering AI-generated. Intervals are 95\%. Patch-decoder always-on is reported twice for ease of comparison.
  \end{minipage}
\end{table*}

\subsection{Delayed and model-generated suggestion}

Here we compare our results for the different annotation sources (C1 vs. C2), as well as the impact of delayed release of review suggestions. These comparisons use different samples and number of participants and should be considered qualitatively. Results for all primary and secondary conditions are reported and compared in \Cref{tab:exploratory-by-class}.

\paragraph{Accuracy across annotation sources}
The first comparison in Table~\ref{tab:exploratory-by-class} is for the two model-generated suggestions under the always-visible condition. 
Neither retrieval model has managed to achieve statistically significant assistance on the mixed-balanced set or on the AI-generated videos alone. They also resulted in lower response bias-shift, with the Patch decoder model showing no bias towards more AI-generated responses. This is interesting, as we know that engagement with the review suggestion was not dependent on the annotation source (see \Cref{sec:engagment}), meaning this reduction of bias is not due to less engagement with the aid suggestion in this case. 
Another explanation can be that the human-generated references on real videos were deliberately placed in plausible areas within the real video, to not make the judgment rely on the proxy of randomly placed tubes within real videos. 
The models, on the other hand, not finding an anomaly, may have recommended no review suggestions or recommendations in places where it is clear there is no anomaly, which deterred the reviewers less from their own judgment. 

In terms of helping viewers correctly discriminate between real and fake videos, the bounding-box predictor (the worse of the two models) achieved a slightly negative, though not statistically significant, sensitivity change, meaning it did not help users discriminate better. 
The Patch decoder model, which has better anomaly recall (see \Cref{sec:data_anno}), did have a positive sensitivity change that seems close to the human reference one (0.08 versus 0.10); however, it has a much wider confidence interval, and these results are not reliably comparable from this data.

\paragraph{Accuracy under delayed release of review suggestions}

Unlike the different annotation sources, the different timing of review-suggestion release did impact the level of engagement with the aid (see \Cref{sec:engagment}). It can therefore be surprising to see that the Reveal after 6-second, human-reference condition had the highest accuracy lift for AI-generated video of all conditions. This, however, is not because this presentation mode helps reviewers discriminate better. Instead, it is completely driven by a larger response-bias shift. It would seem that revealing the suggestion after 1-video watch has made participants doubt their own judgment the most.  

Revealing the suggestions a little later, after 10 seconds, or just after 2 video watches, relaxes the response-bias shift back to a similar level to the always-visible condition. The median time-to-judgment for this condition was 10.3 seconds, just over the 10-second mark, while for the aided reveal after a 6-second trial, the corresponding time was 12.8 seconds. Because the delay counts watched playback, these times cannot show whether viewers decided before the reveal. The longer wait shrinks the bias shift but shows no gain in sensitivity.

For the patch-decoder model, which did not suffer from a response-bias shift in the always-visible condition, introducing a 10-second delay in releasing the review suggestions led to the appearance of the response-bias shift, to a level similar to the 10-second delay with human references. It also reduced the sensitivity change to a similar level. Thus, although the 10-second delay presentation showed a better lift on the mixed-balance video set, this was driven by the higher bias towards answering ``AI-generated''. 

Overall, the always-on human-reference condition performed the best on the overall mix and contributed to the highest sensitivity change. However, these results suggest that a good enough, but not perfect, model may outperform this condition if its suggestions lead to less response-bias shift.

%% file: sections/06-discussion.tex
\section{Discussion}\label{sec:discussion}

\paragraph{A promising direction, but a non-trivial path to successful deployment} \looseness=-1
The assistant, as tested, is clearly not deployment-ready. In its best configuration, the assistance did raise participants' accuracy on the study's 2:1 generated-to-real video mix by +3.0\,pp. However, this was driven more by a response-bias shift that led participants to judge more videos as AI than by true discrimination between real and fake videos, and led to worse accuracy on real videos. As this is the case, on a balanced mix of 1:1 generated-to-real videos, we estimate the overall assistance improvement to be reduced and no longer statistically reliable, as the impact of the response-shift component will be neutralised.
This also suggests that on a mix where AI-generated videos are the minority, the impact may be harmful to accuracy; however, we do not know if the bias is dependent on the user's perception of the prevalence of AI-generated videos within the set, as this was not tested. 

\looseness=-1
No configuration we tested had a statistically reliable improvement in sensitivity, i.e., in participants' ability to better discriminate between real and fake videos, for the number of participants we tested per condition. Nonetheless, the results indicate that it can be a promising direction. First, as viewers used the aid, 71\% of always-visible participants opened at least one suggested region, and they did so selectively, on 38\% of trials for the hardest generated videos compared to only 11\% for the easiest videos (\Cref{tab:engagement-difficulty}). More importantly, on the hardest videos, those where unaided reviewers were weakest, we see the highest lift: +15.5\,pp for generated videos with unaided accuracy up to 36\% (\Cref{fig:diff-results}).
These results do support the hypothesis behind this research direction, i.e., that directing people's attention to inspectable evidence can help people find what they would otherwise miss, provided there is something to find. However, these effects are more subtle than the induced bias, and therefore, it is not clear if a successful, deployable tool can be developed using review suggestions only. 

\paragraph{What a deployable detector would need}
A real-world deployment will not be able to rely on human-generated annotations, unless a human moderator is involved. To be considered for deployment, a detection model needs to be able to produce a statistically significant improvement in sensitivity. 

Neither of the models tested was able to produce 
a reliable accuracy gain. 
The patch decoder (the stronger of the two) shows a sensitivity point estimate close to the human reference (+0.08 vs +0.10, but with much wider confidence intervals over our data). 
However, this model produced no bias shift, meaning that it did not make viewers unnecessarily suspicious on real videos, an important feature for a deployable model. 
Indeed, our human-reference results show that a useful model needs not only to be able to recall genuine anomalies, but also to avoid plausible false positives on real videos, because those contribute to unnecessary suspicion on real videos. 
We must consider, however, that such a model may implicitly report judgments -- if it shows no or fewer suggestions on videos it considers real, the user may revert to the less cognitively demanding task of judging the video a fake whenever review suggestions appear without investigating them thoroughly, undermining one of the key design requirements of the aid (DR1). 

\looseness=-1
This result indicates that we might need to reconsider this design choice. 
If the goal is to maximise accuracy, it is possible that a detector that discriminates at the video level and shows suggestions only for videos it believes are generated -- using the review regions as an explanation to be verified -- would likely produce a larger lift, because it would concentrate the bias shift where we have evidence that it helps. 
However, this might end up equivalent to, or not far from, tools that provide judgments, if reviewers stop inspecting regions and treat the appearance of suggestions as a reliable signal. 
Here, a more accurate model might further increase users' trust and reliance on its suggestions, potentially leading them to follow incorrect predictions and perform worse than they would unaided when the model is wrong \citep{nguyen_believe_2018}.

\subsection{Limitations}

The study uses 60 five-second videos per participant and a 1:2 mix of real and generated videos, yielding a modestly hard set of short clips in terms of unaided accuracy; effects may differ for longer videos, other generators, and videos that contain different kinds of content (e.g., people). 
Participants were recruited from the general public and have likely put a different amount of effort into the study, which we were not able to measure. We also did not collect data on prior experience with AI generators or any demographic information from participants. As in similar works, repeating these experiments with professional or highly dedicated reviewers (e.g., police officers investigating evidence that might have been tampered) may result in significantly different findings. 
The suggestion source (e.g., manual reference, models) was assigned between participants, ran in different recruitment waves, and included different numbers of participants; thus the human-versus-model comparison should be treated as descriptive rather than quantitatively comparable. 
This study evaluates only one version of the assistive interface and cannot therefore report the impact of specific design choices, for example, the contributions of specific wording such as ``Evidence'' and ``Reveal hint'', the focused replay, and region selection to either the sensitivity change or the response-bias shift. The code for this project can be found at \url{https://github.com/ksturtzkopf/looking-for-trouble}

%% file: sections/07-conclusion.tex
\section{Conclusion}

\looseness=-1
In this study, we asked whether directing a reviewer's attention to anomalous regions, without stating a verdict, improves the detection of AI-generated videos. We found that reviewers engaged with the suggestions, more so on the videos they found hardest. For human-reference annotations, which were always on, we found a statistically significant overall lift and a more significant gain on the generated video. However, the gain came mainly from a shift towards answering ``AI-generated'' rather than from better discrimination, and resulted in worse accuracy on real video compared to unaided judgments. The largest gains were on the hardest videos, i.e., where unaided accuracy was lowest. This suggests that even verdict-free assistance does not, in this case, leave the reviewer's judgement intact, as the mere presence of a suggestion can increase user suspicion.
For this approach to be deployable, a detector must be precise enough on authentic footage that its suggestions do not mislead, which may in itself lead to automation-bias. Overall, this study presents research findings and trends on the potential of review suggestions to improve the detectability of AI-generated video, but does not prove that a successful deployable tool can be produced using only review suggestions. Nonetheless, this work takes an important step towards understanding how to help people identify AI-generated content in an agency-preserving manner.

%% file: sections/08-appendix.tex
\section{Generating Automated Review Suggestions}\label{app:models}
\begin{figure}[htbp]
  \centering
  \includegraphics{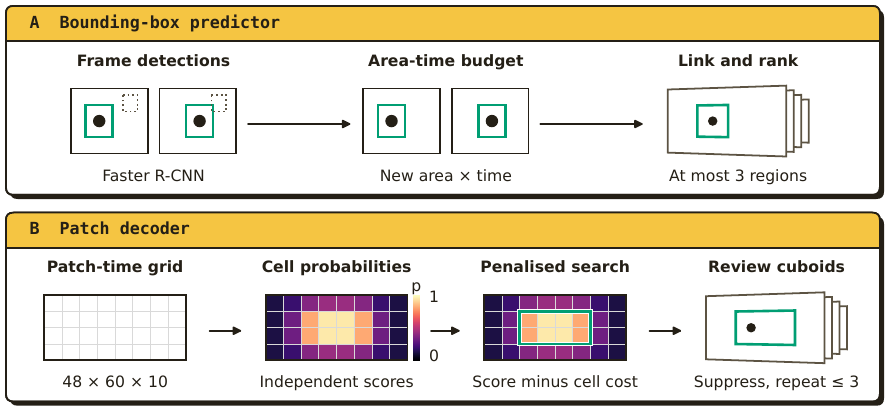}
  \caption{Construction of automated review suggestions.
  (A) Faster R-CNN predicts framewise boxes, an allocator selects them under a budget for newly covered area-time, and a linker joins touching or overlapping boxes at most two frames apart.
  Episodes spanning fewer than two frames are removed, and at most three regions are ranked by their highest detector confidence.
  (B) A feed-forward network independently scores the $48 \times 60 \times 10$ patch-time cells using motion, predicted saliency, position and motion validity.
  The decoder selects the space--time block with the greatest total cell score after subtracting a per-cell penalty of 0.65, suppresses its cells, and repeats until three regions are selected or no positive-valued block remains.
  The grids show one illustrative time slice, while receding output planes show temporal extent.
  Green outlines with white borders mark regions.
  Boxes and probabilities are illustrative, and the displayed grid is reduced for readability.}
  \label{fig:model-schematic}
  \Description{Two pipeline rows beneath yellow headers.
  The bounding-box row has three stages showing framewise detections, area-time selection, and combined temporal linking and ranking illustrated by a slightly yawed sequence of output frames.
  The patch row shows a grid, a probability map with a zero-to-one scale, a selected rectangle, and a matching rectangle across receding output frames.
  The output illustrates variable box bounds for the predictor and fixed spatial bounds for a patch cuboid.}
\end{figure}

We use two models to generate at most three ranked spatio-temporal review regions per video (Figure~\ref{fig:model-schematic}).
Both models provide locations for inspection rather than video-level authenticity verdicts.

GeneVA \citep{kang_geneva_2025} also frames generated-video artefact localisation as bounding-box prediction, using a detector with temporal fusion.
Our bounding-box predictor uses a fine-tuned Faster R-CNN \citep{ren_faster_2015} to predict anomaly boxes independently in each frame.
It selects boxes under an area-time budget and links detections across frames, drawing on temporal linking for action localisation \citep{singh_online_2017}.
Our linker joins touching or overlapping boxes that are at most two frames apart and ranks the resulting regions by their highest detector confidence.
 
The patch decoder uses a fixed space--time grid inspired by patch-based anomaly detection \citep{ramachandra_street_2020}.
Our grid divides each five-second video into $48 \times 60$ spatial cells and ten half-second bins.
A small feed-forward network scores each cell independently using motion, SalFoM-predicted saliency \citep{moradi_salfom_2024}, position and a motion-validity indicator.
The motion feature uses Farnebäck optical flow \citep{farneback_two-frame_2003}, subtracts the frame’s median movement, averages the residual magnitude within each cell and time bin, and converts it to a within-video percentile.
The decoder adapts the subvolume search of \citet{yuan_discriminative_2011}, selecting the contiguous rectangular block with the greatest summed cell score after subtracting a per-cell penalty.
It suppresses selected cells and stops after three regions or when no positive-valued region remains. 

\section{Video difficulty analysis for all primary and secondary conditions}
\label{app:per-video}

\begin{figure*}[p]
  \centering
  \includegraphics[width=\textwidth]{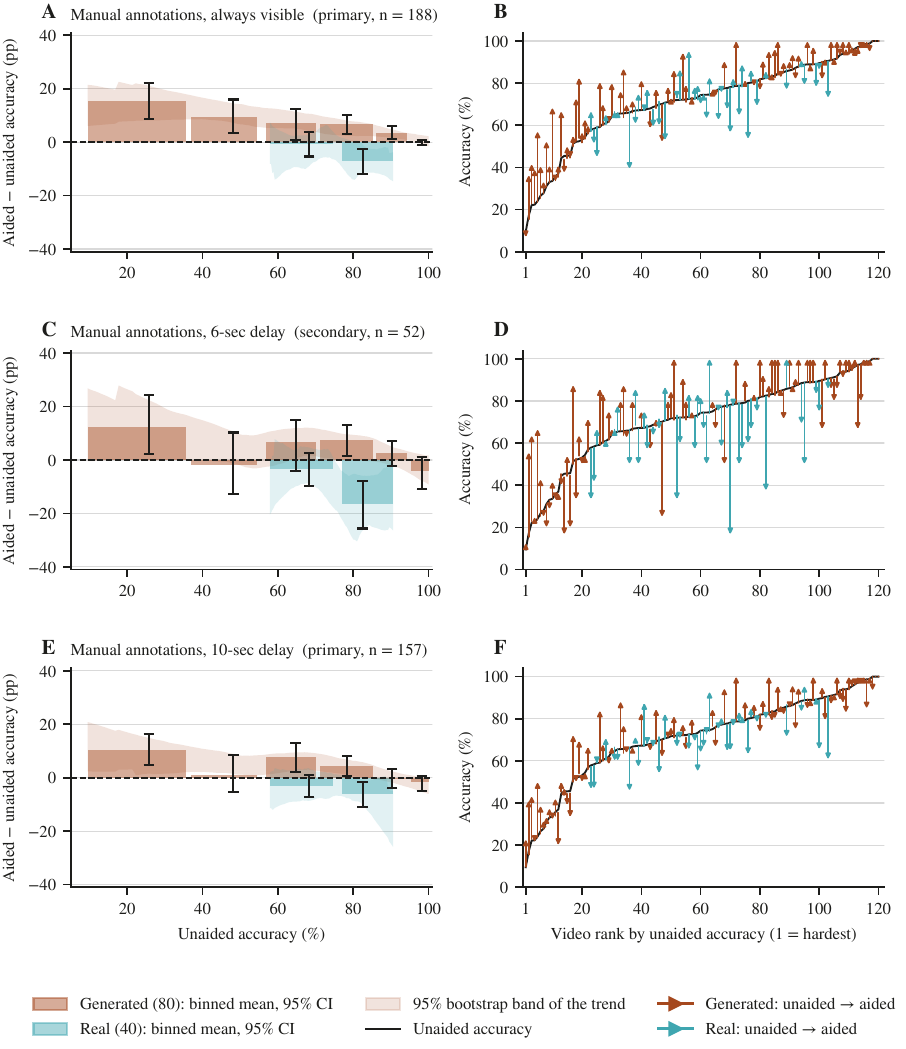}
  \Description{Six-panel figure in three rows for the manual-annotation conditions: always
    visible (188 participants), 6-second delay (52), and 10-second delay (157). Left panels plot the aided-minus-unaided accuracy change against unaided accuracy as bars with 95\% confidence intervals, rust for the 80 generated videos and teal for the 40 real videos, with a shaded band showing the uncertainty of the trend. Right panels show each of the
    120 videos ranked from hardest to easiest, with a black line for unaided accuracy and an arrow from unaided to aided accuracy. All three rows share one shape at different amplitudes. Always visible gives +15.5 percentage points (95\% CI +8.5 to +22.2) on the
    11 hardest generated videos, positive bins throughout, and no change on the 10 videos
    already above 95\% accuracy; five of six generated-video bins exclude zero. The 10-second
    delay preserves the hard-end benefit (+10.4, CI +4.8 to +16.4) but halves the mean
    generated-video effect (+3.6 versus +6.8 points), while the mean real-video effect remains negative
    (\(-4.3\) versus \(-3.5\)). The 6-second delay shows the same pattern with wider
    intervals and the largest real-video cost, \(-16.3\) (CI \(-25.6\) to \(-7.9\)) on the 17
    easiest real videos. In every ranked panel the generated and real videos interleave along
    the difficulty axis. On average, generated videos improve and real videos worsen in every row.}
  \caption{\textbf{Per-video assistance effects for the manual-annotation conditions.}
    Rows: always visible (A--B, primary, $n = 188$), 6-sec delay (C--D, secondary, $n = 52$),
    10-sec delay (E--F, primary, $n = 157$). Left: aided-minus-unaided accuracy by unaided accuracy; bars are the mean over the videos in each accuracy range with 95\% bootstrap CIs over videos; shading is the 95\% bootstrap band of a lowess trend through the per-video estimates. Right: unaided (black line) and aided (arrowheads) accuracy per video, ranked from hardest to easiest. Rust: generated (80 videos); teal: real (40). Median aided judgements per video: 26, 7 and 24, respectively.}
  \label{fig:s1-manual}
\end{figure*}

\begin{figure*}[p]
  \centering
  \includegraphics[width=\textwidth]{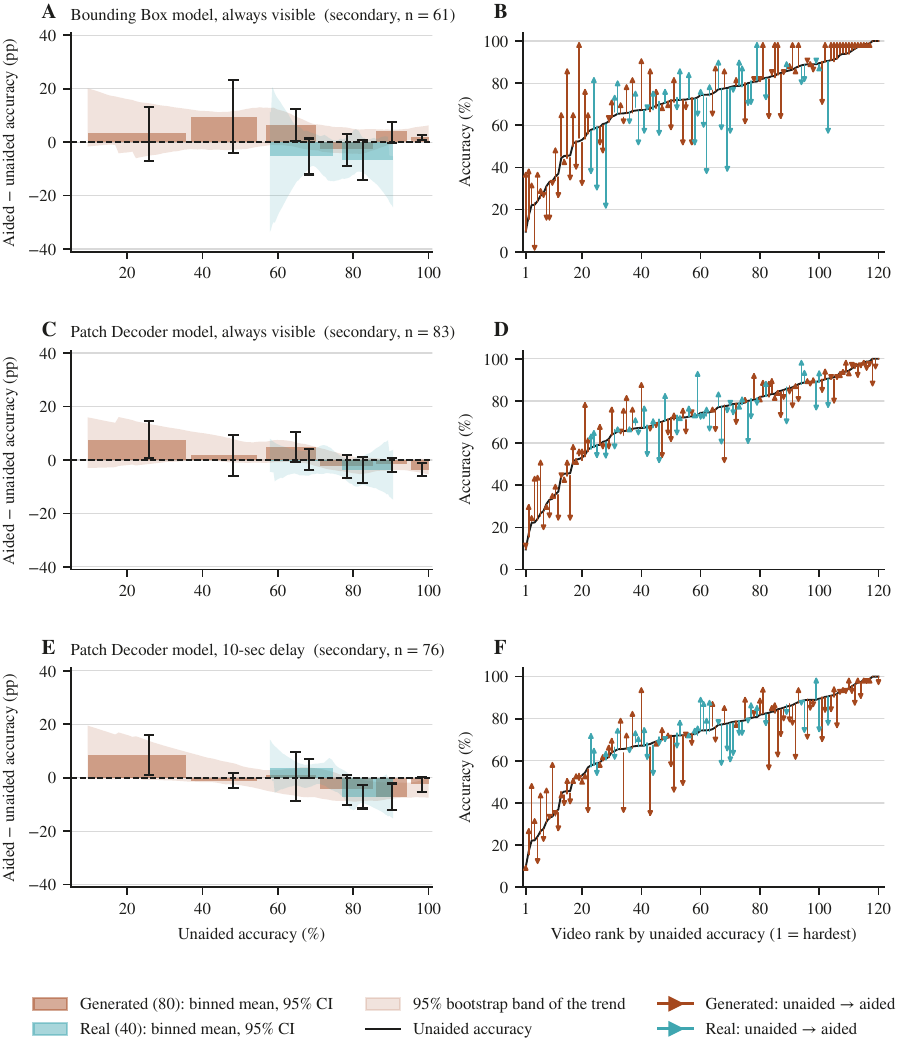}
  \Description{Six-panel figure in three rows for the model-generated-annotation conditions:
    Bounding Box model always visible (61 participants), Patch Decoder model always visible (83), and Patch Decoder model with 10-second delay (76). Panel layout and colours match the previous figure. Generated-video effects vary across the model conditions. The Bounding Box model gives +3.3 percentage points (95\% CI \(-7.1\) to +13.2) on the hardest generated videos and +3.1 on average, with wide intervals from only 10 aided judgements per video. The Patch Decoder always visible gives +7.5 (CI \(+0.6\) to +14.7) on the hardest bin but only +0.7 on average, and a significant negative effect of \(-3.6\) (CI \(-6.1\) to \(-1.2\)) on the easiest generated videos. With a 10-second delay the hardest bin is +8.5 (CI +0.9 to +15.9), the mean is \(-1.6\), and the ceiling bin is \(-2.4\) (CI \(-5.2\) to +0.1).  In both Patch Decoder rows, the generated-video effect is positive in the hardest bin and negative in the easiest. Real-video effects are negative on average in every row (\(-5.8\), \(-1.6\), \(-1.1\) points), so the shift toward answering
    AI-generated is not specific to human-created annotations.}
  \caption{\textbf{Per-video assistance effects for the model-generated-annotation conditions.} Rows: Bounding Box model, always visible (A--B, $n = 61$); Patch Decoder model, always visible (C--D, $n = 83$); Patch Decoder model, 10-sec delay (E--F,$n = 76$); all secondary. Estimation, panel layout, colours and legend as in Figure~\ref{fig:s1-manual}. Median aided judgements per video: 10, 20 and 21 respectively. In both Patch Decoder rows, the generated-video effect is positive in the hardest bin and negative in the easiest.}
  \label{fig:s2-model}
\end{figure*}

Figures~\ref{fig:s1-manual} and~\ref{fig:s2-model} extend the per-video analysis of Figure~\ref{fig:diff-results} to every condition with more than 50 participants. For each condition, a video's unaided accuracy is estimated from one random half of the shared unaided pool and its assistance effect from that condition's aided judgements against the other half, averaged over 200 random splits, so the two axes never share a judgement. The two on-request conditions (15 and 21 participants) are excluded.

